\documentclass[conference,10pt,letterpaper]{IEEEtran}
\usepackage[T1]{fontenc}
\usepackage{amsmath,amssymb}
\usepackage{newtxtext,newtxmath}
\usepackage{booktabs,graphicx,microtype,cite,balance}
\usepackage{tikz,pgfplots,pgfplotstable}
\pgfplotsset{compat=1.18}
\usetikzlibrary{arrows.meta}
\usepackage[hidelinks]{hyperref}
\hypersetup{pdftitle={Reassigning Input Lanes in a Systolic Array for Short Transformer Projections}}

\newcommand{\ceil}[1]{\left\lceil #1\right\rceil}
\newcommand{\tabformat}{\footnotesize\renewcommand{\arraystretch}{1.12}}
\begin{document}
\title{Reassigning Input Lanes in a Systolic Array\\for Short Transformer Projections}
\author{Chiwoo Jeon\\\small\url{https://github.com/Lestgotothehanriver/shape-adaptive-systolic-array}}
\maketitle
\thispagestyle{plain}

\begin{abstract}
Short matrix products leave activation lanes idle in an output-stationary systolic array. We redirect four of these lanes to weights and broadcast activations to two synchronized slabs. An $8\times8$ array thus computes twelve columns per tile through a 128-bit port. In RTL simulation with immediate input service, projections of width 128 take 29.55--30.80\% fewer cycles at one, two and four tokens. The median post-route frequency estimate on an ECP5 falls from 79.51 to 62.29 MHz, leaving an estimated $1.123\times$ throughput ratio for the three jobs together. With four single-port banks, the four-token command ranges from a 24.49\% cycle increase to a 29.56\% reduction depending on weight placement. We derive a tight conflict bound for short and full bands sharing weights. Across 2,048 resident shapes, choosing the best tested layout and mode per shape saves 4.73\% of pooled cycles against a layout-optimized fixed array. Keeping the two-bank weight layout and selecting only the mode saves just 0.009\%. These comparisons exclude layout installation and host overhead.
\end{abstract}


\section{Introduction}
A dense projection applies the same weight matrix to every token in a Transformer layer~\cite{attention}. For batch size $B$, sequence length $L$ and hidden dimension $d$, the projection multiplies a $(BL)\times d$ matrix by a $d\times d$ matrix. During incremental decoding, the projection may contain just one new row per sequence. Increasing $d$ extends the inner product and adds output columns, but leaves the number of input rows unchanged.

An output-stationary array assigns one output element to each processing element (PE). Mapping four rows to eight physical rows leaves half the PEs without a useful output. A straightforward way to occupy the lower half is to send it weights for eight additional columns. The difficulty is that a port sized for eight activations and eight weights per cycle cannot carry four activations and sixteen weights together.

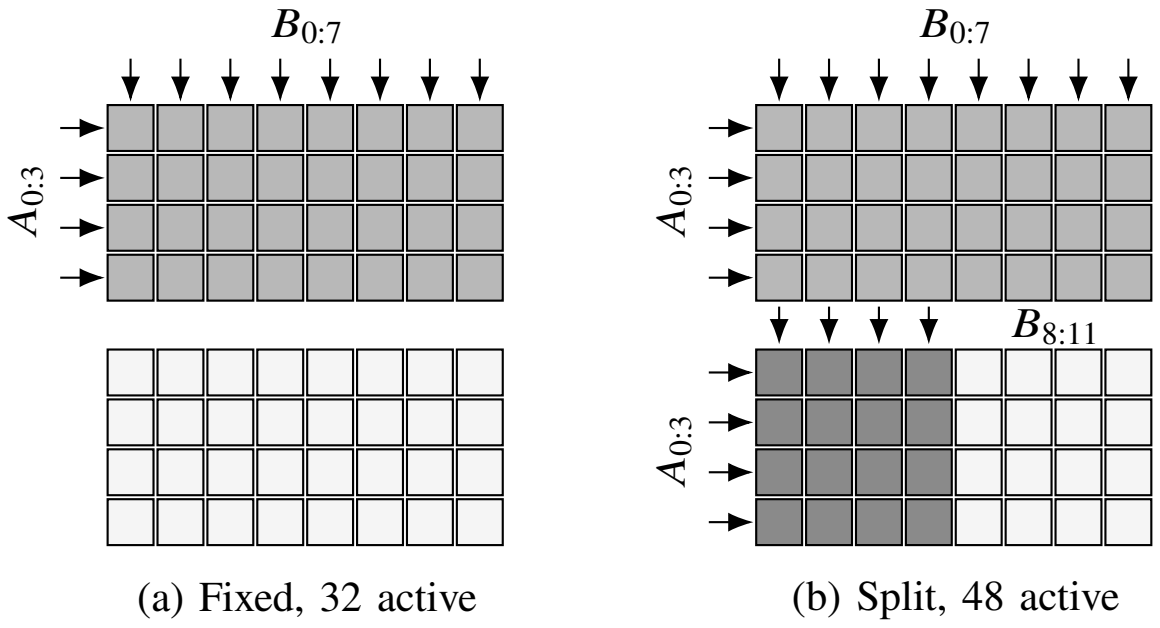
\begin{figure}[t]
\centering
\begin{tikzpicture}[x=3.3mm,y=3.3mm,font=\footnotesize,>=Latex]
\foreach \off/\mode in {0/0,13/1}{
  \begin{scope}[xshift=\off*3.3mm]
  \foreach \i in {0,...,7}{
    \foreach \j in {0,...,7}{
      \def\shade{black!4}
      \ifnum\i<4\def\shade{black!28}\else
        \ifnum\mode=1\ifnum\j<4\def\shade{black!46}\fi\fi
      \fi
      \pgfmathsetmacro{\yy}{7-\i-(\i>3 ? 0.9 : 0)}
      \draw[fill=\shade,thin] (\j,\yy) rectangle ++(.92,.92);
    }
    \draw[->] (\i+.46,8.85) -- ++(0,-.87);
    \ifnum\i<4
      \draw[->] (-.95,7.46-\i) -- ++(.9,0);
      \ifnum\mode=1
        \draw[->] (-.95,2.56-\i) -- ++(.9,0);
        \draw[->] (\i+.46,3.88) -- ++(0,-.76);
      \fi
    \fi
  }
  \node at (4,9.5) {$B_{0:7}$};
  \node[rotate=90] at (-1.65,6) {$A_{0:3}$};
  \ifnum\mode=1
    \node[rotate=90] at (-1.65,1) {$A_{0:3}$};
    \node at (6,3.47) {$B_{8:11}$};
    \node at (4,-2) {(b) Split, 48 active};
  \else
    \node at (4,-2) {(a) Fixed, 32 active};
  \fi
  \end{scope}
}
\end{tikzpicture}
\caption{Physical PE assignments for a four-row tile. Shaded cells compute useful outputs. Each arrow represents one byte per advance. The split mapping feeds four additional weights into the lower half and shares the four active rows of $A$. Subscripts denote inclusive lane indices.}
\label{fig:mesh}
\end{figure}

Figure~\ref{fig:mesh} illustrates a partial solution. The upper half retains eight weight lanes. The lower half receives four additional weights through the unused activation lanes. Both halves consume the same four activations. The peak useful PE count rises from 32 to 48 while the input word remains 16 bytes. Sixteen PEs still have no useful output. Activating all of them would require a different data supply or schedule.

This study asks when the extra four columns justify the circuitry needed to route them. We compare a fixed array, an adaptive array with the same port width, and a third design with a wider port. An independent model separates changes in tile count from changes in propagation distance. We test both terms against command-level RTL traces and examine how the design choice changes with packing cost, clock frequency and the weighting of problem sizes. We then replace the ideal source with synchronous banks, derive a lower bound on conflicts for a shared weight layout and test when software should suppress splitting.

\section{Related Work}
Integer matrix engines such as the first-generation TPU~\cite{tpu} make the relationship between arithmetic capacity and memory supply especially important. SCALE-Sim~\cite{scale} provides a configurable environment for exploring array dimensions, dataflows and bandwidth. SCALE-Sim v3~\cite{scalev3} also models data placement and memory stalls. Our model targets the exact sequencing of one RTL implementation. We use a separate simulator to check the output values and completion time of each command.

Prior Transformer accelerators consider the interaction of attention, feed-forward layers and nonlinear operations~\cite{lu}. Here we isolate the dense products. Consequently, the measured cycle reductions apply to the matrix engine alone. They cannot establish how much time a complete inference system spends in that engine.

Scale-out Systolic Arrays~\cite{scaleout} studies the choice of pod granularity, interconnect and tiling. FlexSA~\cite{flex} and ReDas~\cite{redas} support multiple configurations for heterogeneous matrix shapes. SISA~\cite{sisa} is the closest architectural precedent. It partitions a square array into horizontal slabs with independent scheduling, local operand buffers and a banked global buffer. We do not benchmark against SISA. Our two slabs advance in lockstep and consume the same rows of the left operand. This restriction makes it possible to examine one specific trade-off in isolation, namely the number of extra columns that can be supplied by the idle activation lanes.

\section{Architecture}
\subsection{Operand transport}
Let $A$ have dimensions $M\times K$ and $B$ have dimensions $K\times N$. Each PE stores one signed 32-bit partial sum and registers its eastbound and southbound operands. On each enabled edge, it multiplies the signed 8-bit inputs, sign-extends their 16-bit product and adds the product to the partial sum. The sum wraps modulo $2^{32}$. During a tile, each PE retains its result until the output interface has drained the tile.

The controller traverses row bands of height at most eight. Within a band it visits successive column tiles. A full-width fixed tile consumes one activation for each row and one weight for each column on each reduction step. An external source responds to the controller's row, column and reduction indices. It fills unused byte lanes with zero. Table~\ref{tab:lanes} specifies the input layout before skewing.

\begin{table}[t]
\caption{Input byte assignment for one reduction step}
\label{tab:lanes}
\centering\tabformat
\begin{tabular*}{\columnwidth}{@{\extracolsep{\fill}}lcccc@{}}
\toprule
&\multicolumn{4}{c}{Byte indices in the input word}\\
\cmidrule(l){2-5}
Mapping & 0--3 & 4--7 & 8--15 & 16--19\\\midrule
Ordinary & $A_{0:3}$ & $A_{4:7}$ & $B_{0:7}$ & ---\\
Split, 16 B & $A_{0:3}$ & $B_{8:11}$ & $B_{0:7}$ & ---\\
Split, 20 B & $A_{0:3}$ & $B_{8:11}$ & $B_{0:7}$ & $B_{12:15}$\\\bottomrule
\end{tabular*}
\end{table}

\subsection{Mode selection and the slab boundary}
The adaptive engine selects the split mode if at most four rows remain, $N>8$, and the command permits adaptation. The decision depends on the original column count, so all tiles in a row band have the same layout. A compatibility bit disables splitting. The ordinary path advances eight columns per tile. The two split implementations advance twelve and sixteen columns, respectively.

In ordinary mode, the north input of row four comes from the registered south output of row three, with rows numbered from zero. In split mode, a multiplexer at this boundary selects a second skewed stream of $B$. The four left inputs of the lower half then use the corresponding skewed activation taps of the upper half. The final four lower columns receive zeros on their north inputs in the 16-byte design. The 20-byte design uses its extra four lanes at these inputs.

The same state machine controls both halves. A job cannot use the lower slab for an unrelated product. This restriction avoids an additional command queue and prevents the halves from advancing at different times. It also means that both halves stall if the single input word is unavailable.

\subsection{Control and output ordering}
A command accepted in the idle state latches the dimensions and compatibility bit. Each tile starts with a clear edge that resets partial sums and skew registers. It also captures the mode decision. The feeder advances the mesh only on an accepted input word. After the last input, the controller injects zeros until the last useful product reaches its PE. The output phase then emits four consecutive 32-bit elements per accepted beat.

For local output row $i$ and four-word group $g$, the selector reads physical row $i+4\lfloor g/2\rfloor$, starting at physical column $4(g\bmod 2)$. Only split tiles use $g\geq2$. The mapping restores the logical column order without a reorder buffer. The last beat of a row carries a four-bit lane mask. During output backpressure, the output indices and the accumulated data remain unchanged. The last accepted write asserts the completion pulse.

\section{Latency and Traffic Model}
\subsection{Tile latency}
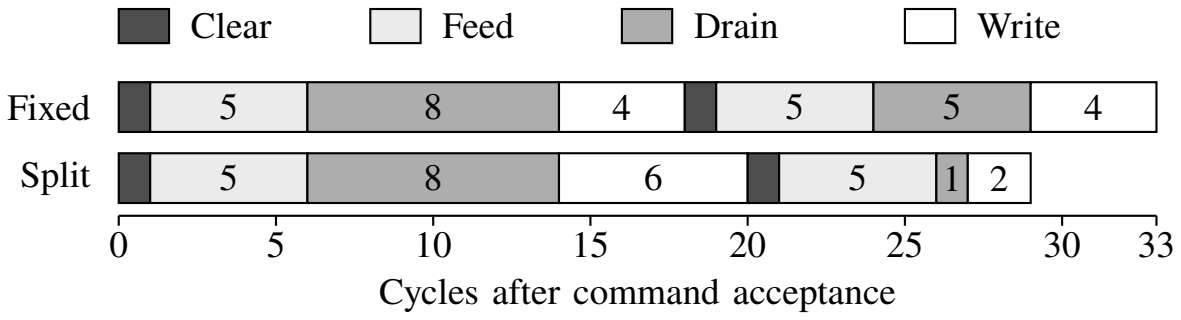
\begin{figure}[t]
\centering
\begin{tikzpicture}[x=2.08mm,y=4.7mm,font=\scriptsize]
\foreach \y/\name in {1/Fixed,0/Split}{
  \node[anchor=east] at (-.3,\y+.34) {\name};
}
\newcommand{\phase}[5]{%
  \draw[fill=#4,thin] (#1,#2) rectangle ++(#3,.7);
  \node at (#1+#3/2,#2+.35) {#5};}
\foreach \x/\y/\d/\e in {0/1/8/4,18/1/5/4,0/0/8/6,20/0/1/2}{
  \phase{\x}{\y}{1}{black!70}{}
  \phase{\x+1}{\y}{5}{black!8}{5}
  \phase{\x+6}{\y}{\d}{black!32}{\d}
  \phase{\x+6+\d}{\y}{\e}{white}{\e}
}
\foreach \x in {0,5,10,15,20,25,30,33}{
  \draw (\x,-.18) -- ++(0,-.14) node[below,inner sep=1pt] {\x};}
\draw (0,-.18) -- (33,-.18);
\foreach \x/\tone/\name in {0/70/Clear,8/8/Feed,16/32/Drain,25/0/Write}{
  \draw[fill=black!\tone,thin] (\x,2.25) rectangle ++(1.6,.48);
  \node[anchor=west] at (\x+1.7,2.49) {\name};
}
\node at (16.5,-1.3) {Cycles after command acceptance};
\end{tikzpicture}
\caption{Predicted schedule for $(M,K,N)=(2,5,13)$ with immediate service. The fixed tiles cover eight and five columns. The split tiles cover twelve and one. Each dark strip is one clear cycle. External pauses in the corresponding RTL trace are excluded here.}
\label{fig:time}
\end{figure}

Let $u$ be the number of rows in a band, $w$ the selected column step, and $v\leq w$ the number of useful columns in a tile. In local slab coordinates $(i,j)$, operand $A$ is delayed by $i$ advances and travels $j$ horizontal hops. Operand $B$ is delayed by $j$ advances and travels $i$ vertical hops. Both operands of product $z$ arrive on advance
\begin{equation}
 t(i,j,z)=z+i+j,\qquad 0\le z<K.
\end{equation}
A split resets the local row and column indices of the lower slab. Its longest useful path cannot exceed that of the upper slab. Numbering advances from zero, the final product lands on advance $K-1+D$, where
\begin{equation}
 D(u,v)=(u-1)+\min(v,8)-1.
 \label{eq:drain}
\end{equation}
The first $K$ advances overlap pipeline filling. The only remaining propagation cost is $D$. With four results per output beat, serialization takes $E(u,v)=u\ceil{v/4}$ accepted writes. Including one clear edge and $S$ blocked edges gives
\begin{equation}
 T_{u,v}=1+K+D(u,v)+E(u,v)+S.
 \label{eq:tile}
\end{equation}
Figure~\ref{fig:time} shows an example in which the two designs execute the same number of tiles. Input and write counts are identical. All four saved cycles come from the shorter path in the final tile.

\subsection{Savings for one short band}
Write $q_w=\ceil{N/w}$ and let $v_\ell$ denote the actual width of tile $\ell$ in a band. Since each $w$ is divisible by four, all but the last tile finish on an output beat boundary. Therefore,
\begin{equation}
 \sum_{\ell=1}^{q_w}E(u,v_\ell)=u\ceil{N/4}.
\end{equation}
For a band with $u\leq4$, both mappings use the same rows. In the absence of external stalls, substituting~\eqref{eq:drain} into~\eqref{eq:tile} and summing over the band yields
\begin{align}
 T_w &= q_w(K+u-1)+u\ceil{N/4}\nonumber\\
     &\quad+\sum_{\ell=1}^{q_w}\min(v_\ell,8).
\end{align}
The last sum equals $N$ in the fixed design. Subtracting the split cost from the fixed cost gives
\begin{align}
 \Delta_w &= (q_8-q_w)(K+u-1)\nonumber\\
          &\quad+\sum_{\ell=1}^{q_w}\max(v_\ell-8,0).
 \label{eq:delta}
\end{align}
The first term counts the cost avoided by removing tiles. The second counts columns processed in parallel with the first eight. Both terms are nonnegative for $w\in\{12,16\}$. This explains why a split can help even if the tile count stays constant. The derivation assumes that the same rows fit in one band in both designs. Replacing every eight-row band with two four-row bands breaks this assumption.

\subsection{Utilization and bandwidth}
For the complete command, $T=\sum T_{u,v}$ and $W=MKN$ useful MACs. The ideal arithmetic bound is $\ceil{W/64}$ cycles. Useful throughput is $W/T$, utilization is $U=W/(64T)$, and $64T-W$ counts unused PE-cycle slots. Time spent clearing and writing contributes to the denominator. A product with a zero operand still counts if it belongs to the requested matrix product.

With $b$ bytes in each input word and 16 bytes per output beat, the transferred bytes $Q$ and useful input bytes $P$ are
\begin{align}
 Q&=\sum_{\rm tiles}\bigl[bK+16E(u,v)\bigr],\\
 P&=\sum_{\rm tiles}K(u+v).
\end{align}
The reuse factor $2W/P$ counts operand uses per useful input byte. For a shared service limit of $\beta$ bytes per cycle, throughput cannot exceed $\min(64,W\beta/Q)$. The model charges the complete input word even for partial tiles. The source may require additional transactions behind the port to assemble that word.

If the first request is serviced immediately and subsequent reads are separated by $p$ clocks, the additional wait is $(K-1)(p-1)$ cycles per tile. A different cost arises when the split layout alone requires extra packing. An average unhidden delay of $h$ cycles per split read preserves a benefit precisely when
\begin{equation}
 h < \frac{\Delta_w}{Kq_w}.
 \label{eq:threshold}
\end{equation}

\section{Experimental Method}
\subsection{Selection of the candidate}
Before implementing the RTL, we evaluated five mapping policies on the Cartesian product of $M\in\{3,6,11,19,37\}$, $K\in\{23,96\}$ and $N\in\{7,15,47,96\}$. The 40 pilot shapes are separate from the evaluation grid. All policies have 64 physical MACs. The always-split policies advance four rows at a time. The adaptive policies retain the eight-row step and split only the final short band.

\begin{table}[t]
\caption{Pilot speedup over the fixed array on 40 shapes}
\label{tab:pilot}
\centering\tabformat
\begin{tabular*}{\columnwidth}{@{\extracolsep{\fill}}lrrrrr@{}}
\toprule
Policy & B/beat & Min. & Geom. & Max. & Losses\\\midrule
Fixed &16&1.000&1.000&1.000&0\\
Always split &16&0.541&0.840&1.461&28\\
Always split &20&0.541&1.082&1.898&8\\
Adaptive &16&1.000&1.064&1.461&0\\
Adaptive &20&1.000&1.153&1.898&0\\\bottomrule
\end{tabular*}
\end{table}

The 16-byte always-split design lost on 28 shapes (Table~\ref{tab:pilot}). Doubling the number of row bands can outweigh the increase from eight to twelve columns, since each band rereads the weights. We selected the adaptive 16-byte variant for the primary comparison. The 20-byte variant quantifies the benefit of supplying four further weights every cycle. It uses 25\% more peak input bandwidth.

\subsection{RTL verification}
The fixed and two adaptive configurations are separate elaborations of a common SystemVerilog design. The C++ driver supplies dense operands at addresses requested by the RTL and records the elapsed edges between command acceptance and completion. The last accepted output edge is included. The driver receives no predicted cycle count. Commands run consecutively without intervening resets after an initial test that aborts a partially consumed job.

NumPy computes each reference result with signed 64-bit arithmetic and converts it to the low 32 bits. The scoreboard checks every accepted output against the reference, rejects duplicate or out-of-range writes and requires full output coverage. Two directed cases reach $2{,}147{,}483{,}648$ and $-2{,}147{,}498{,}880$ before conversion. Other directed cases exercise zero and identity matrices, negative values, extreme input values, short and long dimensions, and compatibility mode.

Each configuration executes 11 directed jobs, 1,100 independently seeded randomized jobs, 26 performance samples and four service-rate tests. The same job list is reused across configurations. A separate Python program compares the trace summaries with the predicted read, split-read, write and cycle counts. For tests with externally imposed pauses we compare the internal schedule after accounting for observed blocked edges.

\subsection{Workloads and aggregation}
The primary experiment measures a single batch-one projection at $K=N=128$, with $M=L$ ranging from one to 512 by powers of two. Additional RTL jobs cover width 512, attention scores and values, feed-forward expansion and contraction, and a cached decoding step. The collection of 26 jobs deliberately samples several kernels and does not approximate their relative frequencies in a model.

The analytical grid crosses the ten sequence lengths with $d\in\{128,256,512,768,1024\}$ and batch sizes $b_s\in\{1,2,4,8\}$. Each scenario contains 200 points. Let $r=L$ for the encoder and $r=1$ for a cached decoding step with context length $L$. Table~\ref{tab:grid} gives the matrix dimensions and multiplicities. We sum command latencies within a grid point. Attention heads execute separately. The projection rows combine the batch and token dimensions.

\begin{table}[t]
\caption{Modeled products per layer with eight attention heads}
\label{tab:grid}
\centering\tabformat
\begin{tabular*}{\columnwidth}{@{\extracolsep{\fill}}lrrrr@{}}
\toprule
Product & $M$ & $K$ & $N$ & Count\\\midrule
Query, key, value, output & $b_s r$ & $d$ & $d$ & 4\\
Feed-forward expansion & $b_s r$ & $d$ & $4d$ & 1\\
Feed-forward contraction & $b_s r$ & $4d$ & $d$ & 1\\
Attention scores & $r$ & $d/8$ & $L$ & $8b_s$\\
Attention values & $r$ & $L$ & $d/8$ & $8b_s$\\\bottomrule
\end{tabular*}
\end{table}

For sample $i$ let $s_i=T_{8,i}/T_{w,i}$ denote the cycle speedup. The arithmetic and geometric means give each ratio equal weight. The pooled speedup $\sum_i T_{8,i}/\sum_i T_{w,i}$ instead represents executing each sample once. We also report the mean fractional cycle reduction $\operatorname{mean}_i(1-1/s_i)$. These quantities need not rank a given gain equally.

\subsection{FPGA tool flow}
We used Verilator 5.049 for simulation, Yosys 0.65+71 for synthesis and nextpnr-ecp5 0.10-75 for placement and routing. Each top includes the command interface, skew registers, all MACs, control and output selection. The common target is an ECP5 LFE5U-85F, speed grade 6, CABGA756 package. Three routing seeds use a 50 MHz internal clock constraint. Out-of-context routing excludes board I/O timing. The external memory and the logic that gathers packed input words are outside the synthesized top.

\section{Results}
\subsection{Correctness and prediction error}
All 1,141 jobs passed on each configuration, with 443,702 output words checked per configuration. The model predicted the start-to-completion latency exactly for all 865 deterministic schedules per configuration. The other 276 jobs per configuration had zero residual after adding measured wait cycles. This second comparison checks internal cycle accounting but does not predict the behavior of an external memory.

The waveform for the first directed test provides a check on Fig.~\ref{fig:time}. The fixed command completed in 36 cycles with three blocked edges. The split command completed in 34 cycles with five blocked edges. Removing the observed waits gives 33 and 29 cycles, respectively. A comparison based only on the unstalled schedules would overstate the saving in this particular trace.

\begin{figure*}[t]
\centering
\pgfplotstableread[col sep=comma]{pairs.csv}\measurements
\begin{tikzpicture}
\pgfplotsset{
  studyaxis/.style={
    width=.466\textwidth,height=4.65cm,
    log basis x=2,xmin=.85,xmax=620,
    xtick={1,2,4,8,16,32,64,128,256,512},
    xticklabels={1,2,4,8,16,32,64,128,256,512},
    xlabel={Sequence length (tokens)},tick align=outside,
    tick label style={font=\footnotesize},label style={font=\footnotesize},
    ymajorgrids,grid style={black!16,line width=.22pt},
    axis line style={black!70,thin},every axis plot/.append style={line width=.7pt},
    unbounded coords=discard,filter discard warning=false,
    restrict expr to domain={\coordindex}{0:9},
    legend style={draw=none,fill=none,font=\footnotesize,cells={anchor=west}},
  },
  fixedline/.style={black,mark=o,mark size=2.2pt,mark options={fill=white,solid}},
  adapt/.style={blue!65!black,dashed,mark=square*,mark size=1.55pt,mark options={solid}},
  wide/.style={red!60!black,densely dotted,mark=triangle*,mark size=1.15pt,mark options={solid}}
}
\begin{semilogxaxis}[studyaxis,name=util,ymin=0,ymax=92,ytick={0,20,40,60,80},
             ylabel={Useful PE utilization (\%)},legend pos=south east]
  \addplot[fixedline] table[x=m,y expr={25600*\thisrow{m}/\thisrow{fixed}}] \measurements;
  \addlegendentry{Fixed, 16 B}
  \addplot[adapt] table[x=m,y expr={25600*\thisrow{m}/\thisrow{adaptive}}] \measurements;
  \addlegendentry{Adaptive, 16 B}
  \addplot[wide] table[x=m,y expr={25600*\thisrow{m}/\thisrow{wide}}] \measurements;
  \addlegendentry{Adaptive, 20 B}
\end{semilogxaxis}
\begin{loglogaxis}[studyaxis,at={(util.east)},anchor=west,xshift=18mm,
             ymin=800,ymax=260000,ylabel={Command latency (cycles)}]
  \addplot[fixedline] table[x=m,y=fixed] \measurements;
  \addplot[adapt] table[x=m,y=adaptive] \measurements;
  \addplot[wide] table[x=m,y=wide] \measurements;
\end{loglogaxis}
\end{tikzpicture}
\caption{Verilator measurements for batch-one projections with $K=N=128$. Utilization counts useful products over the entire command. The latency axis is logarithmic. The curves coincide for the seven tested lengths divisible by eight. The 20-byte implementation has a wider input port.}
\label{fig:projection}
\end{figure*}
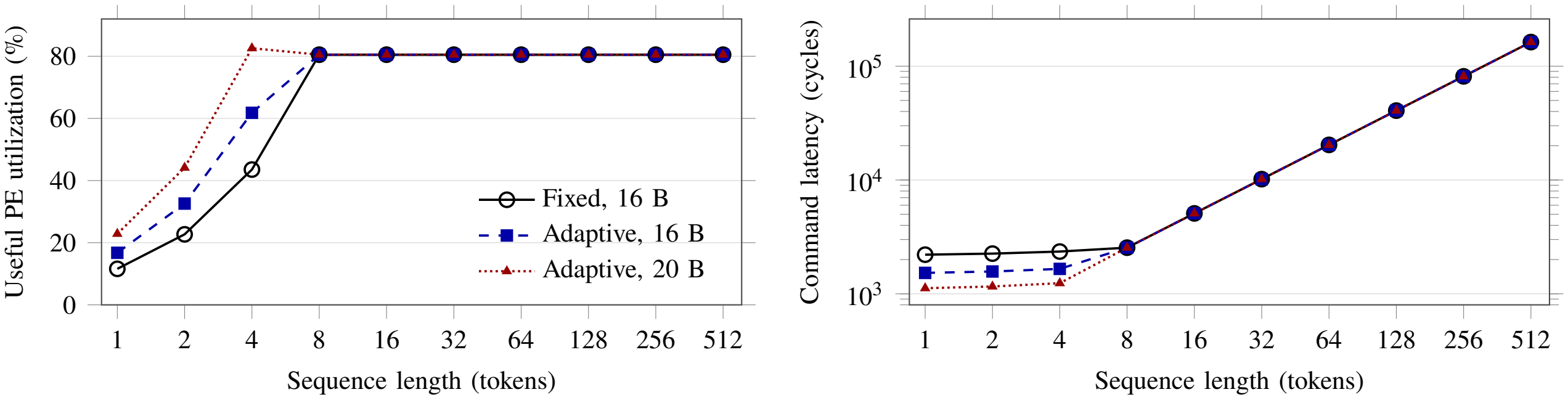

\begin{table}[t]
\caption{Measured projection latency and useful PE utilization}
\label{tab:projection}
\centering\tabformat
\begin{tabular*}{\columnwidth}{@{\extracolsep{\fill}}rrrrrr@{}}
\toprule
&\multicolumn{3}{c}{Cycles}&\multicolumn{2}{c}{Utilization (\%)}\\
\cmidrule(lr){2-4}\cmidrule(l){5-6}
$L$ & Fixed & Split 16 B & Split 20 B & Fixed & Split 16 B\\\midrule
1&2,208&1,528&1,120&11.59&16.75\\
2&2,256&1,571&1,160&22.70&32.59\\
4&2,352&1,657&1,240&43.54&61.80\\
8&2,544&2,544&2,544&80.50&80.50\\
16&5,088&5,088&5,088&80.50&80.50\\
32&10,176&10,176&10,176&80.50&80.50\\
64&20,352&20,352&20,352&80.50&80.50\\
128&40,704&40,704&40,704&80.50&80.50\\
256&81,408&81,408&81,408&80.50&80.50\\
512&162,816&162,816&162,816&80.50&80.50\\\bottomrule
\end{tabular*}
\end{table}

\subsection{Four-token projection}
Table~\ref{tab:projection} and Fig.~\ref{fig:projection} show the primary measurements. At four tokens the fixed mapping uses sixteen tiles, each costing $1+128+10+8=147$ cycles. The 16-byte adaptive mapping uses ten twelve-column tiles at 151 cycles each, followed by one eight-column tile at 147 cycles. Both write 128 output beats. The difference of 695 cycles consists of five fewer clears, 640 fewer input edges and 50 fewer propagation edges. Equation~\eqref{eq:delta} gives the same difference as $5(128+4-1)+10(12-8)$.

For the same 65,536 useful MACs, unused capacity falls from 84,992 to 40,512 PE-cycle slots. Throughput increases from 27.86 to 39.55 MACs per cycle. The throughput increase of 41.94\% and latency reduction of 29.55\% describe the same job with different denominators. The number of accepted input words falls from 2,048 to 1,408, reducing total bus traffic from 34,816 to 24,576 bytes. Neither count includes memory transactions behind the interface.

\subsection{Dependence on matrix shape}
At $L=1$ and $L=2$, the equal-width design reduces latency by 30.80\% and 30.36\%, respectively. The other seven lengths on the power-of-two grid consist entirely of eight-row bands. All three configurations follow the same schedule on those bands. This does not imply a hard cutoff at eight tokens. For instance, a twelve-row product contains a final four-row band that can use the split path.

The supplemental samples show why $N$ matters as well. For a four-token, 512-wide projection, the latency falls from 33,984 to 23,001 cycles. In contrast, the product of a $4\times64$ query and a $64\times4$ transposed key already fits across the array and takes 75 cycles in both designs. Multiplication of the corresponding $4\times4$ attention matrix by a $4\times64$ value matrix takes 184 versus 150 cycles. The reduction dimension in the last product is small, so serialization accounts for a larger share of latency.

\begin{table*}[t]
\caption{Speedup over the fixed design. The two RTL groups overlap. Each model row aggregates 200 collections of GEMMs.}
\label{tab:means}
\centering\tabformat
\begin{tabular*}{.96\textwidth}{@{\extracolsep{\fill}}llrrrrrrrr@{}}
\toprule
Source & Input & Jobs & Faster & Slower & Maximum & Arithmetic & Geometric & Pooled & Mean cycle reduction\\\midrule
RTL, projections & 16 B & 10&3&0&1.445&1.130&1.114&1.0063&9.07\%\\
RTL, projections & 20 B & 10&3&0&1.971&1.281&1.219&1.0101&14.51\%\\
RTL, all kernels & 16 B & 26&11&0&1.486&1.173&1.155&1.0612&12.17\%\\
RTL, all kernels & 20 B & 26&11&0&1.992&1.375&1.306&1.0975&19.70\%\\\midrule
Model, encoder & 16 B & 200&60&0&1.498&1.071&1.060&1.0009&4.83\%\\
Model, encoder & 20 B & 200&60&0&1.995&1.145&1.107&1.0014&7.44\%\\
Model, decode & 16 B & 200&200&0&1.498&1.359&1.345&1.3318&24.77\%\\
Model, decode & 20 B & 200&200&0&1.997&1.759&1.708&1.6164&39.27\%\\\bottomrule
\end{tabular*}
\end{table*}

\subsection{Workload weighting}
Table~\ref{tab:means} separates the measured kernels from the modeled layer totals. At equal input width, three short projections account for the entire geometric speedup of $1.114\times$. Executing each projection once reduces the total from 329,904 to 327,844 cycles. The longest projection alone contributes 162,816 cycles to each sum. This explains the much smaller pooled speedup of $1.0063\times$.

In the encoder grid, large values of $BL$ dominate the pooled cost. Only 60 of 200 points benefit. The decode grid holds the query length at one, so short projections remain common even when the context is long. The modeled geometric speedup is $1.345\times$ in this case. These totals exclude cache management, cross-attention, nonlinear operations and host gaps between commands. No text generation or translation workload was timed.

\subsection{Service rate and packing cost}
Table~\ref{tab:service} holds the operands fixed and varies the time between input beats. At a period of eight cycles the fixed command takes 16,576 cycles and the 16-byte adaptive command takes 11,436. Both absolute latencies increase. Because the fixed design rereads more packets, its latency grows faster.

\begin{table}[t]
\caption{Measured cycles at $(4,128,128)$ with spaced reads}
\label{tab:service}
\centering\tabformat
\begin{tabular*}{\columnwidth}{@{\extracolsep{\fill}}rrrrr@{}}
\toprule
Period & Input B/cycle & Fixed & Adaptive & Speedup\\\midrule
1&16&2,352&1,657&1.419\\
2&8&4,384&3,054&1.435\\
4&4&8,448&5,848&1.445\\
8&2&16,576&11,436&1.449\\\bottomrule
\end{tabular*}
\end{table}

The service experiment applies the same delay to both mappings. A split-specific packing penalty has the opposite effect. Equation~\eqref{eq:threshold} gives $695/1408=0.4936$ cycles per split read for the four-token example. Half a cycle per read would increase the adaptive latency to 2,361 cycles, nine more than the fixed design. One extra cycle would reduce the speedup to $0.767\times$. These two cases are sensitivity calculations, not RTL measurements of a memory controller.

\section{When the memory layout reverses the result}
\label{sec:banks}
\subsection{A controlled change in operand placement}
We connect each 128-bit core to the same four independent synchronous single-port banks. Each holds 4,096 words of 32 bits, for a total of 64 KiB. One word stores four signed bytes at a common reduction index. Banks 0 and 1 hold the first and second groups of four activations within an eight-row band. A short band needs only bank 0. We stripe consecutive groups of four weights over banks $(2,3)$ or $(2,3,1)$ in round-robin order. Activations and weights occupy disjoint addresses. Neither layout replicates weights. The operands are resident at command start. Both configurations use the same loader and one layout bit.

The first synchronous read adds one cycle to each tile. Subsequent reads overlap consumption of the previous packet. If a fourth word needs a busy bank, the controller holds the first three words and fetches the fourth on the next edge. It issues no requests for missing groups. Let $d_{\ell b}$ count the words requested from bank $b$ for a single reduction step of tile $\ell$. With no output stalls the predicted time is
\begin{equation}
 T_{\rm resident}=T_{\rm ideal}+\sum_\ell
 \left[1+K\left(\max_b d_{\ell b}-1\right)\right].
 \label{eq:bank}
\end{equation}
Here $T_{\rm ideal}$ sums Eq.~\eqref{eq:tile} with $S=0$. The two layouts require at most two reads from any one bank per step. Requests from distinct steps cannot share an issue slot. This last restriction matters when interpreting the bound below.

\subsection{A lower bound for a shared weight layout}
Consider a short split band and a full eight-row band reading the same $N$ columns at one reduction index. Fix the activation placement above and allow each weight word to reside in any one of the four banks. Let $R_s$ and $R_f$ sum the excess service slots $\max_b d_{\ell b}-1$ across the short and full bands, respectively. Let $G=\ceil{N/4}$ count weight words, including a masked last word, and let $H=\lfloor G/3\rfloor$. With aligned four-byte words, independent packet service and no replication,
\begin{equation}
 R_s+R_f\ \geq\ H .
\end{equation}
To see this, group the first $3H$ words into successive triples. Each triple occupies one split packet even if its last word is masked. Every triple without a word in bank 1 must contend in the short band: three weights and one activation then share at most three banks. For every other triple, mark one weight in bank 1. In the full band, each marked word competes with the second activation group. Even two marks in one eight-column tile incur two excess slots, since that bank must supply three words. Thus each triple contributes at least one excess slot across the two schedules. A partial final tile cannot reduce the sum.

The two-bank stripe alternates banks 2 and 3, producing one replay per triple and none for a remaining pair or singleton. The three-bank stripe places exactly every third word in bank 1. No adjacent pair repeats a bank. The endpoints are therefore $(H,0)$ and $(0,H)$ for every width. Exhaustive enumeration of all $4^6$ assignments at $N=24$ gives three nondominated pairs: $(2,0)$, $(1,1)$ and $(0,2)$, attained by 8, 40 and 28 assignments. This enumeration evaluates bank demand only. The RTL implements the two endpoint layouts. If one resident matrix serves $a$ short and $b$ full bands with common $K$, extra service costs at least $KH\min(a,b)$ cycles. Placing weights over three banks attains the bound for $a\ge b$ and two banks attains it otherwise. This result assumes fixed band schedules and excludes prefetch across packets.

\subsection{RTL test and software selection}
\begin{table}[t]
\caption{Cycles with resident operands, $K=N=128$. Each pair uses the same layout. The last column selects the faster command on the adaptive core with two weight banks.}
\label{tab:resident}
\centering\tabformat
\begin{tabular}{r rr rr r}
\toprule
&\multicolumn{2}{c}{Two banks}&\multicolumn{2}{c}{Three banks}&Selected\\
\cmidrule(lr){2-3}\cmidrule(lr){4-5}
$M$ & Fixed & Adaptive & Fixed & Adaptive & Two banks\\
\midrule
1 &2224&2819&2224&1539&2224\\
2 &2272&2862&2272&1582&2272\\
4 &2368&2948&2368&1668&2368\\
8 &2560&2560&3840&3840&2560\\
12&4928&5508&6208&5508&4928\\
\bottomrule
\end{tabular}
\end{table}
At four rows, two weight banks force a second read for each of ten complete split tiles at every reduction step. The final eight columns fit in one read. The adaptive command takes $1657+11+10(128)=2948$ cycles. A third weight bank eliminates all 1,280 replays, reducing latency to 1,668 cycles against 2,368 for the fixed core (Table~\ref{tab:resident}). At eight rows the second activation group returns. Ten weight groups now conflict with it. Both cores slow down by 50\%. At twelve rows the two layouts charge the adaptive job for conflicts in different bands and yield identical totals. Comparing only against a fixed core using three weight banks would obscure the faster fixed alternative.

We simulated both cores and the adaptive core with splitting disabled in Verilator 5.054. For each layout and command type we crossed nine row counts, three depths and eighteen widths, then added sixteen cases with output backpressure. All 3,012 commands passed a scalar integer scoreboard covering 744,792 outputs. Equation~\eqref{eq:bank} matched all 2,916 unstalled commands. Adding observed output waits accounted for the remaining 96. The wrapper supports $M\le16$ and $K,N\le128$.

For a given resident layout, a host routine evaluates Eq.~\eqref{eq:bank} with and without splitting before dispatch. It sets the compatibility bit only when splitting costs more. With two weight banks the original rule wins on 155 of 486 unstalled shapes, ties on 276 and loses on 55. With three it wins on 210 and ties on 276. Replaying the host decisions against both measured command paths selects the lower cycle count on every unstalled shape. The decision uses dimensions and layout alone. Host computation and weight installation time are excluded.

\subsection{Separating layout choice from mode choice}
We sweep every integer $1\le M\le16$, $1\le N\le128$ at $K=128$ without output stalls. For each shape, we run identical operands on three command paths and two layouts. All 12,288 commands pass the scoreboard and match Eq.~\eqref{eq:bank}. The sweep overlaps the earlier grid. We sum cycles once per shape.

\begin{table}[t]
\caption{Resident cycles for 2,048 shapes. Wins and losses compare each policy with the best fixed layout per shape.}
\label{tab:sweep}
\centering\tabformat
\begin{tabular*}{\columnwidth}{@{\extracolsep{\fill}}lrrr@{}}
\toprule
Policy & Cycles & Wins & Losses\\\midrule
Fixed, best layout &3,975,680&0&0\\
Adaptive rule, two banks &4,275,920&64&896\\
Select mode, two banks &3,975,312&64&0\\
Select mode, three banks &4,951,760&512&1,408\\
Select mode and layout &3,787,696&512&0\\\bottomrule
\end{tabular*}
\end{table}

The fixed core can always use two weight banks without conflicts. For a short final band, define $D_s=\Delta_{12}+q_8-q_{12}$ to include the synchronous startup cycles saved. Let $b$ count preceding full bands. Splitting costs $KH$ extra cycles with two weight banks and $bKH$ with three. The best saving over the fixed baseline is thus
\begin{equation}
 \max\{0,D_s-KH\min(1,b)\}.
\end{equation}
This assumes $N>8$ and one eligible band. Other shapes can match the baseline by using two banks. At $M=12$ and $K=N=128$, $D_s=700$ and either split layout costs 1,280 replay cycles. Suppressing the split on two banks gives the best latency of 4,928 cycles.

Table~\ref{tab:sweep} reports minima over measured alternatives, assuming free placement before each command. At $M=1$--4 the total drops from 622,080 to 434,280 cycles. At $M=9$--12 it falls by only 184 cycles across 512 shapes. Here only widths 9--12 and 17--20 benefit. A full band prevents the layout from eliminating all conflicts when $H>0$. Over the entire grid, joint selection saves 187,616 cycles over mode selection on two banks. Additional unhidden placement costs of that size would erase this advantage.

\section{Implementation Cost of the Array Cores}
\subsection{Logic resources}
Table~\ref{tab:area} reports mapped primitives for the complete top. All three configurations infer 64 multipliers. The 16-byte adaptive design adds 104 LUT4s and three flip-flops. The number of generic multiplexer operators rises from 45 to 58 before technology mapping, with nine parallel multiplexer operators in each design. Their widths vary. The final count of dedicated expansion multiplexers can fall because some selections fit in LUTs. The total cell count aggregates unlike primitives and should not be used as a die-area estimate.

\begin{table}[t]
\caption{ECP5 synthesis results by primitive}
\label{tab:area}
\centering\tabformat
\begin{tabular*}{\columnwidth}{@{\extracolsep{\fill}}lrrr@{}}
\toprule
Primitive & Fixed & Adaptive 16 B & Adaptive 20 B\\\midrule
LUT4 & 1,888 & 1,992 & 2,033\\
Flip-flop & 3,518 & 3,521 & 3,696\\
CCU2C & 1,091 & 1,098 & 1,102\\
MULT18X18D & 64 & 64 & 64\\
PFUMX & 169 & 167 & 172\\
L6MUX21 & 18 & 15 & 17\\\midrule
Total & 6,748 & 6,857 & 7,084\\\bottomrule
\end{tabular*}
\end{table}

\subsection{Timing and the mode register}
In the initial design the mode decision was combinational. With routing seed 1, an internal critical path ran from the remaining row count through the selection logic to an accumulator in the lower half. The existing clear edge provides a place to register the decision without adding a cycle. Since the upper slab always spans eight physical columns, the drain count can be computed directly from the number of columns remaining before the new mode is available.

We resynthesized all configurations, including the fixed design, after this change. Table~\ref{tab:timing} shows the final internal estimates. The median for the 16-byte adaptive configuration increased from 56.65 to 62.29 MHz. Placement and routing also changed between revisions, so this difference includes more than the delay of a single register.

\begin{table}[t]
\caption{Post-route internal frequency estimates in MHz}
\label{tab:timing}
\centering\tabformat
\begin{tabular*}{\columnwidth}{@{\extracolsep{\fill}}lrrrr@{}}
\toprule
Configuration & Seed 1 & Seed 2 & Seed 3 & Median\\\midrule
Fixed &79.51&75.70&81.04&79.51\\
Adaptive 16 B &62.29&70.84&57.46&62.29\\
Adaptive 20 B &62.66&69.09&68.75&68.75\\\bottomrule
\end{tabular*}
\end{table}

All nine final routes met the 50 MHz internal constraint. If the designs run at different frequencies, the ratio of elapsed times is
\begin{equation}
 \frac{\tau_{\rm fixed}}{\tau_{\rm adaptive}}=
 \frac{T_{\rm fixed}}{T_{\rm adaptive}}
 \frac{f_{\rm adaptive}}{f_{\rm fixed}}.
\end{equation}
The ten-projection geometric cycle advantage survives only if the frequency ratio exceeds 0.898. At the separate median estimates, the ratio is 0.783 and the implied geometric speedup falls to $0.873\times$. The internal estimates provide a sensitivity test. The experiment did not establish operating frequencies on a board.

\subsection{Throughput for a fixed amount of work}
For a sequence of commands, the ratio of completed work per second uses sums of cycles before division. With the median estimates, running all ten lengths once takes $329904/79.51\approx4149$ microseconds on the fixed core and $327844/62.29\approx5264$ on the adaptive core (using unrounded frequencies). The estimated rate ratio is $0.788\times$, or 21.17\% less work per second and 26.86\% more time. The break-even frequency ratio is $327844/329904=0.9938$. By comparison, restricting the sequence to lengths 1, 2 and 4 gives $6816/4756$ times the frequency ratio, or $1.123\times$.

Across the nine Cartesian combinations of three estimates per core, the pooled rate ranges from $0.714$ to $0.942\times$ for all lengths and from $1.016$ to $1.341\times$ for the short subset. These extrema summarize sensitivity to the observed routes. They are not confidence intervals. The two conclusions hold across these combinations but depend on the workload and clock policy. At a common 50 MHz the respective ratios are $1.006$ and $1.433\times$.

Pooled useful PE utilization changes from 79.38\% to 79.88\% across all lengths, independent of clock frequency. The similar numerical value of the adaptive utilization and the relative rate is coincidental. Normalizing the median-clock rate by LUT4 count gives a relative rate per LUT4 of $0.788(1888/1992)=0.747$. This metric excludes other resources and power. All timing calculations here apply only to cores with the ideal input service.

\subsection{How much short work is enough?}
\begin{figure}[t]
\centering
\begin{tikzpicture}
\begin{axis}[width=.47\textwidth,height=5.2cm,xmin=0,xmax=100,
 ymin=.67,ymax=1.5,xtick={0,20,40,60,80,100},ytick={.7,.8,.9,1,1.1,1.2,1.3,1.4},
 xlabel={Fixed-core cycles in short jobs (\%)},ylabel={Relative throughput},
 tick label style={font=\scriptsize},label style={font=\footnotesize},
 legend style={font=\scriptsize,draw=none,at={(.02,.98)},anchor=north west},
 domain=0:100,samples=61,grid=major,grid style={black!10}]
\addplot[thick,blue!60!black] {1/(1-x/100*2060/6816)};
\addlegendentry{Common clock}
\addplot[thick,red!75!black] {.78336968/(1-x/100*2060/6816)};
\addlegendentry{Median clocks}
\addplot[dashed,black] {1};
\draw[densely dotted] (axis cs:71.68,.67)--(axis cs:71.68,1);
\fill[red!75!black] (axis cs:71.68,1) circle (1.7pt);
\node[font=\scriptsize,anchor=west] at (axis cs:72,.9) {71.68\%};
\end{axis}
\end{tikzpicture}
\caption{Predicted throughput relative to the fixed array as the share of short work varies. One short sequence includes one command each at lengths 1, 2 and 4. The dashed line denotes equal throughput.}
\label{fig:mix}
\end{figure}
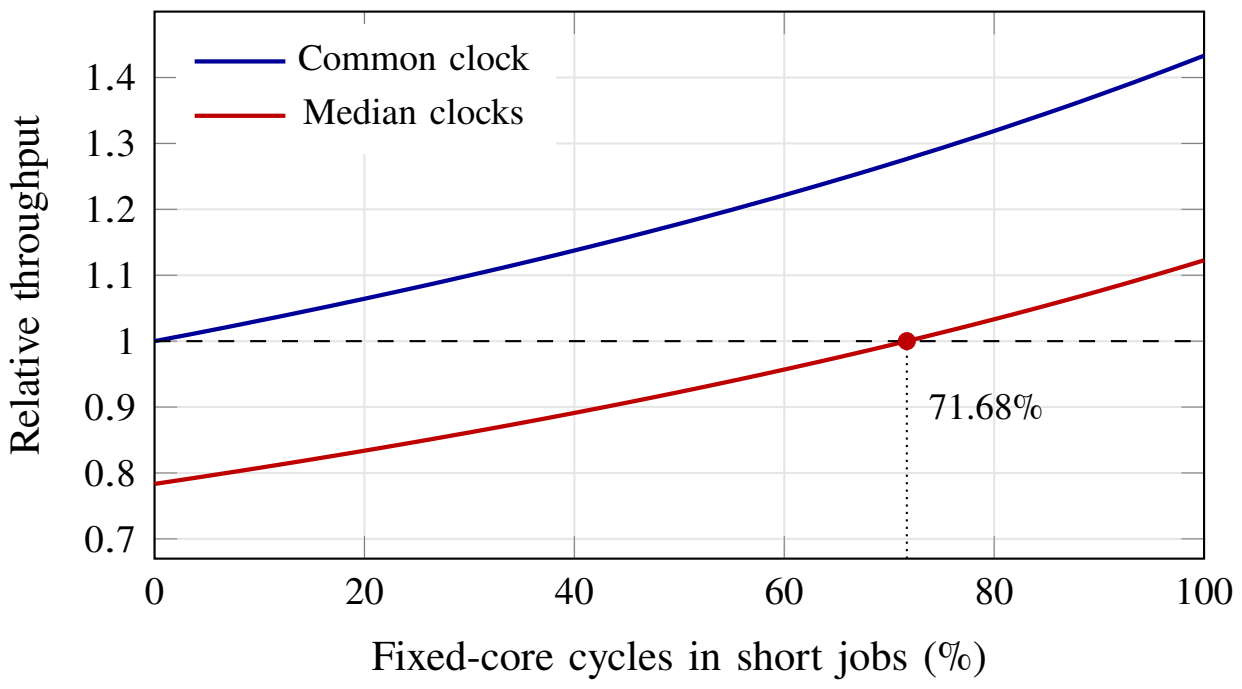

Let $p$ be the fraction of fixed-core cycles spent on repetitions of the three-command short sequence. The remaining commands are drawn from the seven lengths with equal cycle counts. At a frequency ratio $r$, the relative rate becomes
\begin{equation}
 S(p)=\frac{r}{1-p(1-4756/6816)}.
\end{equation}
At the median ratio, the short sequence must account for more than 71.68\% of baseline cycles to win (Fig.~\ref{fig:mix}). In the ten-command experiment three of ten jobs are short, yet they consume only 2.07\% of baseline cycles. A count of requests alone can therefore be misleading. Changing the mix within the short sequence changes this threshold.

\section{Limitations}
The FPGA results exclude the scratchpad wrapper. Its address arithmetic, bank routing and holding registers could change the achievable frequency and resource cost. Section~\ref{sec:banks} measures simulated latency after loading. An end-to-end comparison would include data conversion, capacity misses and the cost of switching layouts.

Both arrays wait for one tile to finish writing before the next begins. A fixed engine with double buffering, fused projections or independent requests could hide part of this overhead. The arithmetic lower bound does not model those alternatives. Likewise, inactive slots need not be electrically quiet. The experiments provide no energy or power estimates.

The evaluation uses synthetic matrices and a regular grid of lengths. The result for a deployed model depends on its joint distribution of batch size, sequence length and operator type. A service dominated by long encoder inputs could see little benefit even at a common clock.

\balance
\section{Conclusion}
Four otherwise unused activation lanes can supply four more output columns without widening the input word. For a short final band, the cycle saving separates into a reduction in tile count and a reduction in propagation distance. With resident operands, the same four-row split either saves 700 cycles or costs 580 cycles. The choice depends on which banks supply weights. A static layout that removes conflicts for short bands can introduce conflicts when both activation groups return. On the dense grid, 187,800 of the 187,984 cycles saved by joint selection come from products with at most four rows. Layout selection must account for the full bands that reuse the same weights.

\section*{Reproducibility}
The base implementation (commit \texttt{cbc1d29}) includes the SystemVerilog sources, NumPy reference, Verilator driver, per-command records and FPGA build scripts. The archived tables distinguish simulated commands from modeled layer totals. The revision adds \texttt{scripts/sweep.sh} to generate the dense grid and \texttt{models/sweep.py} to check the archived \texttt{sweep.csv}. This work has not undergone peer review.

\section*{Disclosure}

The author designed, implemented, executed, analyzed, plotted, drafted, revised, and verified all experiments and reproducibility checks. OpenAI Codex was used minimally for auxiliary coding and editing assistance; all scientific decisions, measurements, and conclusions are solely the author's responsibility.

\bibliographystyle{IEEEtran}
\bibliography{refs}
\end{document}